\newif\ifapslayout
\IfFileExists{revtex4-2.cls}{%
  \apslayouttrue
  \documentclass[aps,prx,reprint,superscriptaddress,floatfix,nofootinbib]{revtex4-2}%
}{%
  \documentclass[10pt,twocolumn]{article}%
  \usepackage[letterpaper,margin=0.75in,columnsep=0.25in]{geometry}%
  \usepackage[numbers,sort&compress]{natbib}%
}

\usepackage[T1]{fontenc}
\usepackage{lmodern}
\usepackage{amsmath,amssymb}
\usepackage{graphicx}
\usepackage{xcolor}
\usepackage[hidelinks]{hyperref}
\IfFileExists{orcidlink.sty}{\usepackage{orcidlink}}{%
  \newcommand{\orcidlink}[1]{\href{https://orcid.org/#1}{\textsuperscript{ORCID}}}%
}

\definecolor{correctionblue}{RGB}{0,65,170}
\newif\ifshowcorrections
\showcorrectionstrue

\newcommand{\panel}[3]{%
  \begin{minipage}[t]{#2\textwidth}
  \centering
  \IfFileExists{#1.pdf}{\includegraphics[width=\linewidth]{#1.pdf}}{%
    \IfFileExists{#1.eps}{\includegraphics[width=\linewidth]{#1.eps}}{%
      \fbox{\parbox[c][16mm][c]{\dimexpr\linewidth-2\fboxsep-2\fboxrule\relax}{%
        \centering\footnotesize Figure file: \texttt{#1.eps}}}%
    }%
  }\par\smallskip
  \textbf{(#3)}
  \end{minipage}%
}

\newcommand{\jcap}{JCAP}
\newcommand{\apss}{Astrophys. Space Sci.}
\newcommand{\paperTitle}{Black Strings with a Quantum Oppenheimer--Snyder Correction}
\newcommand{\authorBarbosa}{L.~G. Barbosa\,\orcidlink{0009-0007-3468-3718}}
\newcommand{\authorPanah}{B.~Eslam Panah\,\orcidlink{0000-0002-1447-3760}}
\newcommand{\authorSilva}{F.~M. da Silva\,\orcidlink{0000-0003-2568-2901}}

\newcommand{\affBrazil}{Departamento de F\'{\i}sica, Centro de Ci\^{e}ncias F\'{\i}sicas e Matem\'{a}ticas,\\
  Universidade~Federal~de~Santa~Catarina, Caixa Postal~5064, 88035-972~Florian\'{o}polis, SC, Brazil}

\newcommand{\affIran}{Department of Theoretical Physics, Faculty of Basic Sciences,\\
  University of Mazandaran, P.O.~Box~47416-95447, Babolsar, Iran}

\newcommand{\affAzerbaijan}{Center for Theoretical Physics, Khazar University,
  41~Mehseti Street, AZ1096~Baku, Azerbaijan}

\newcommand{\abstractText}{%
We derive an exact, static black-string solution with a negative cosmological
constant by sourcing Einstein's equations with an anisotropic effective
stress tensor adapted from the quantum Oppenheimer--Snyder model. The metric
function combines an anti-de Sitter term, a classical mass term, and a
repulsive correction proportional to $r^{-4}$. The curvature invariants
diverge at the origin, where the singularity is timelike for positive
quantum deformation. Within the admissible parameter range, the outer
horizon hides the singularity and merges with the inner horizon at
extremality. We compute the temperature, entropy, and an energy obtained by
integrating the first law. On the nonextremal branch, the heat capacity
at fixed couplings is positive and the Helmholtz free energy is negative
relative to the chosen zero of energy. We extend the first law to varying
cosmological pressure and quantum coupling and obtain the corresponding
Smarr relation. Finally, we derive the scalar quasinormal frequencies in
the near-extremal $\mathrm{AdS}_2$ throat under ingoing and Dirichlet
boundary conditions.%
}

\begin{document}
\ifapslayout
  \title{\paperTitle}
  \author{\authorBarbosa}
  \email{leonardo.barbosa@posgrad.ufsc.br}
  \affiliation{\affBrazil}
  \author{\authorPanah}
  \email{eslampanah@umz.ac.ir}
  \affiliation{\affIran}
  \affiliation{\affAzerbaijan}
  \author{\authorSilva}
  \email{franciele.m.s@ufsc.br}
  \affiliation{\affBrazil}
  \begin{abstract}
    \abstractText
  \end{abstract}
  \maketitle
\else
  \twocolumn[{%
    \begin{@twocolumnfalse}
    \begin{center}
      {\LARGE\bfseries \paperTitle\par}
      \vspace{0.8em}
      {\large \authorBarbosa\textsuperscript{1},
      \authorPanah\textsuperscript{2,3}, and
      \authorSilva\textsuperscript{1,4}\par}
      \vspace{0.5em}
      \begin{minipage}{0.82\textwidth}
        \small\raggedright
        \newcommand{\affrow}[2]{\par\noindent\hangindent=1.3em
          \makebox[1.3em][l]{\textsuperscript{#1}}#2\par}
        \affrow{1}{\affBrazil}
        \affrow{2}{\affIran}
        \affrow{3}{\affAzerbaijan}
        \affrow{4}{\affGermany}
      \end{minipage}\par
      \vspace{0.4em}
      {\footnotesize
       \href{mailto:leonardo.barbosa@posgrad.ufsc.br}{leonardo.barbosa@posgrad.ufsc.br}
       \quad \href{mailto:eslampanah@umz.ac.ir}{eslampanah@umz.ac.ir}
       \quad \href{mailto:franciele.m.s@ufsc.br}{franciele.m.s@ufsc.br}\par}
    \end{center}
    \begin{quote}
      \small\textbf{Abstract.} \abstractText
    \end{quote}
    \vspace{1em}
    \end{@twocolumnfalse}%
  }]
\fi

\section{Introduction}
\label{Sec:Introduction}

Black strings are theoretical objects predicted by General Relativity (GR) that possess an event horizon, similar to black holes, but are extended along one spatial dimension, giving them a cylindrical topology. The static cylindrical black string solution in four-dimensional GR with a negative cosmological constant was first obtained by Lemos~\citep{Lemos:1994xp}, and then extended by Lemos and Zanchin~\citep{Lemos:1995cm} to include charge and rotation. Subsequent studies examined black strings stability, thermodynamical properties, Hawking radiation, and its connection to other geometries~\cite{Gregory:1993vy,Gregory:1994bj,Yoo:2011vu,Fatima2012Ap&SS,Ahmed:2025sav,Ahmed2011JCAP,Ahmed2011JCAP2,Lima2023Symm,Jusufi:2022rbt}. Additionally, the influence on black strings of anisotropic quintessence, ordinary or generalized string clouds, and perfect-fluid dark matter has been investigated in many works in the literature~\citep{Ali:2019mxs, Cunha:2022kep,Barbosa:2025scy,Deglmann:2025mcl,Barbosa:2026plw,EslamPanah:2026cjx,Barbosa2026PhLB}, as well as in modified theories of gravity, such as $f(R,T)$, Chern-Simons, dRGT Massive Gravity and Rainbow Gravity~\citep{Tannukij2017EPJC,Cisterna:2018jsx,Darlla:2023qgf,Santos:2026bjq}.

In the case of black holes in RG, the model developed by Oppenheimer and Snyder~\cite{Oppenheimer1939PhRv} seeks to describe the process of formation of these objects through the spherical collapse of dust in a universe described by the Friedmann–Lema\^{i}tre–Robertson–Walker metric. Whereas the quantum Oppenheimer–Snyder (qOS) model~\citep{Lewandowski:2022zce} is an effective loop-quantum-cosmology description of the Oppenheimer–Snyder model, which leads to a correction to the exterior Schwarzschild metric. With the corrections introduced by effective loop quantum gravity, we can obtain black hole solutions where the spacetime can be extended beyond the classical singularity~\cite{Modesto2004PhRvD,Modesto2006CQGra,Bohmer2007PhRvD,Ashtekar2006CQGra,Chiou2008PhRvD,Kelly2021CQGra}. Many works have investigated the thermodynamic properties of loop quantum black holes, calculating their entropy and deriving corrections to the Bekenstein–Hawking formula~\cite{Ashtekar1998PhRvL,Meissner2004CQGra,Rovelli1996PhRvL,Sen2013JHEP}. Other studies have predicted new observable effects that have no classical counterpart~\cite{Gambini2013PhRvL,Gambini2014CQGra,Brahma2021PhRvL}. Some investigations have explored their phenomenological signatures through black hole shadows, light rings, and quasinormal modes~\cite{Konoplya2025PhRvD,Liu2024PhLB,Yang2023EPJC,Ye2024PhLB,Skvortsova2025EPJC}, as well as their potential gravitational-wave signatures~\cite{Tu2023PhRvD,Yang2025JCAP,Gong2026EPJC}. Additionally, it has been proposed that ultralight loop quantum black holes could constitute a possible component of dark matter~\cite{Modesto2009PhRvD,Calza2025PhRvD}. Although different approaches to quantization have been proposed~\cite{Zhang2023Univ}, some studies suggest that distinct quantization prescriptions can, at least in certain cases, lead to the same physical predictions~\cite{Zhang2023Univ}. For a comprehensive review of this subject, see~\cite{Perez2017RPPh}.

Here we want to implement a similar quantum correction to the black string solution by adapting the radial profile of the qOS model to a static cylindrical source in Einstein gravity. The correction adds a positive $r^{-4}$ term to the lapse and the
resulting effective stress tensor is anisotropic, with equal temporal and
radial mixed components and equal pressures in the two transverse
directions. The correction dominates at small radius, while the negative cosmological constant sets the leading behavior at large radius. Setting the qOS coupling to zero recovers the classical static black string.

 We examine how it changes the
curvature singularity and determine when the inner and outer horizons
coalesce. We then use the outer horizon to calculate the temperature and
entropy, obtain the energy by integrating the first law, and examine
the heat capacity and Helmholtz free energy. Varying the cosmological
pressure and qOS coupling yields the extended first law and the Smarr
relation~\cite{Smarr1973PhRvL1,Smarr1973PhRvL}.

Near-horizon scalar equations have been used to study charged pair
production in near-extremal Reissner--Nordstr\"om and BTZ black holes
\citep{Chen:2012zn,Latifi:2025fya}. Here we consider a neutral scalar
in the near-extremal AdS$_2$ throat. Its angular and longitudinal
momenta enter the radial equation through an effective mass. We solve
the Klein--Gordon equation in this limiting geometry and derive the
throat spectrum by imposing an ingoing condition at the outer horizon
and a Dirichlet condition at the AdS$_2$ boundary.

This work is organized as follows. In Sec.~\ref{Sec:FieldEquations}, we
specify the effective source and derive the metric. In
Sec.~\ref{Sec:Horizons}, we examine the curvature, horizons, and extremal
limit. In Sec.~\ref{Sec:Thermodynamics}, we discuss the thermodynamics
at fixed couplings and in the extended phase space. In Sec.~\ref{Sec:QNM},
we derive the near-extremal geometry and its scalar spectrum. Finally,
in Sec.~\ref{Sec:Conclusion}, we summarize the results.
Throughout this work we use units $G=c=1$ and signature $(-,+,+,+)$.

\section{Field equations}
\label{Sec:FieldEquations}

We treat the effective source as a matter contribution to Einstein's
equations. For a negative cosmological constant, those equations read
\begin{equation}
R_{\mu\nu}-\frac{1}{2}Rg_{\mu\nu}+\Lambda g_{\mu\nu}
  =8\pi T_{\mu\nu}.
\label{FieldEq}
\end{equation}
Here $R_{\mu\nu}$ and $R$ are the Ricci tensor and scalar,
$T_{\mu\nu}$ is the effective stress tensor, and $\Lambda=-3/\ell^2$
defines the AdS radius $\ell$.

We take $r$ to be the radial coordinate, $\phi$ the azimuthal angle, and
$z$ the longitudinal coordinate. With the radial lapse denoted by $f(r)$,
the static cylindrical ansatz is
\begin{equation}
ds^2=-f(r)\,dt^2+\frac{dr^2}{f(r)}
     +r^2\,d\phi^2+\frac{r^2}{\ell^2}\,dz^2.
\label{eq:metric}
\end{equation}
The conservation of the anisotropic stress tensor in the spacetime described by the metric of Eq. (\ref{eq:metric}) will give  us the following equation
\begin{equation}
    p_r'+\frac{2}{r}(p_r-p_t)+\frac{f'}{2f}(p_r+\rho)=0,
    \label{eqcons}
\end{equation}
where $\rho$ is the energy density and $p_r$ and $p_t=p_z=p_{\phi}$ are the radial and tangential pressures, respectively. For the anisotropic source  inherited from the qOS, the nonzero mixed components are
\begin{equation}
p_r=-\rho,\qquad p_t=p_{\phi}=p_z=2\rho.
\label{eq:EMT}
\end{equation}
The radial pressure is a tension, $p_r=-\rho$, and consequently the term proportional to $\rho+p_r$ in Eq. (\ref{eqcons}) vanishes, while the azimuthal and
longitudinal pressures are both $2\rho$. As a result, the term $p_r'=-\rho'$ balances the pressure anisotropy $2(p_r-p_t)/r=-6\rho/r$, and Eq. (\ref{eqcons}) reduces to
\begin{equation}
    p_r'=-\rho'=-6\rho/r.
    \label{eqcons2}
\end{equation}
The solution of Eq. (\ref{eqcons2}) will give us the conservation of the tress tensor in the radial direction, which is the inherited qOS radial profile for the effective energy density~\cite{Lewandowski:2022zce}
\begin{equation}
\rho_q=\frac{3\alpha M^2}{8\pi r^6},
\label{eq:rho_q}
\end{equation}
where $M$ is the mass parameter in the metric and $\alpha$ controls the
quantum deformation. We consider $M>0$ and $\alpha>0$, with the classical
solution obtained by taking $\alpha\to0$.

The equal temporal and radial components of the field equations
then give the same equation for $f(r)$,
\begin{equation}
\frac{f'(r)}{r}+\frac{f(r)}{r^2}-\frac{3}{\ell^2}
  =-\frac{3\alpha M^2}{r^6}.
\end{equation}
If we multiply the equation above by $r^2$, we can combine the two terms involving $f$ into a single radial derivative, in the following way
\begin{equation}
\frac{d}{dr}\bigl[rf(r)\bigr]
  =\frac{3r^2}{\ell^2}-\frac{3\alpha M^2}{r^4}.
\end{equation}
Integrating with respect to $r$ yields
\begin{equation}
f(r)=\frac{r^2}{\ell^2}+\frac{C}{r}+\frac{\alpha M^2}{r^4}.
\end{equation}
The choice $C=-2M$ reproduces the classical AdS black string when
$\alpha\to0$. The resulting metric function is
\begin{equation}
f(r)=\frac{r^2}{\ell^2}-\frac{2M}{r}+\frac{\alpha M^2}{r^4}.
\label{eq:f_final}
\end{equation}
The three terms control, respectively, the asymptotic AdS behavior,
the classical mass contribution, and the short-distance correction.
The remaining field equations satisfy
$G^\phi{}_{\phi}+\Lambda=G^z{}_z+\Lambda
=6\alpha M^2/r^6=8\pi(2\rho_q)$.
The curvature calculation below determines what happens where the
repulsive term dominates.

\section{Horizons and curvature singularity}
\label{Sec:Horizons}

We first use scalar curvature invariants to distinguish an intrinsic
singularity from a coordinate degeneracy. We then solve the horizon
condition to identify the parameter range in which the singularity is
hidden from the asymptotic region.

\subsection{Curvature and asymptotic behavior}

The trace of the effective stress tensor determines the Ricci scalar.
Taking the trace of Eq.~\eqref{eq:EMT} and using Eq.~\eqref{eq:rho_q}
gives
\begin{equation}
T^\mu{}_{\mu}=\frac{3\alpha M^2}{4\pi r^6}.
\label{TT}
\end{equation}
The trace of Eq.~\eqref{FieldEq} is
$-\mathcal{R}-12/\ell^2=8\pi T^\mu{}_{\mu}$, so that
\begin{equation}
\mathcal{R}(r)=-\frac{12}{\ell^2}-\frac{6\alpha M^2}{r^6}.
\label{R}
\end{equation}
The source dominates the curvature near the axis and decays at large
radius. For $\alpha>0$, the two limits are
\begin{equation}
\lim_{r\to0}\mathcal{R}(r)=-\infty,
\qquad
\lim_{r\to\infty}\mathcal{R}(r)=-\frac{12}{\ell^2}.
\label{Rlimit1}
\end{equation}
The Kretschmann scalar
$K=R_{\mu\nu\rho\sigma}R^{\mu\nu\rho\sigma}$ also measures contributions
from the full Riemann tensor. For the metric in Eq.~\eqref{eq:metric}, it
takes the form
\begin{equation}
K=\bigl[f''(r)\bigr]^2+\frac{4\bigl[f'(r)\bigr]^2}{r^2}
  +\frac{4\bigl[f(r)\bigr]^2}{r^4}.
\label{K}
\end{equation}
Substituting Eq.~\eqref{eq:f_final} separates the background curvature
from the radius-dependent terms,
\begin{equation}
\begin{aligned}
K={}&\frac{24}{\ell^4}
    +\frac{24(2\ell^2+\alpha)M^2}{\ell^2r^6}\\
   &-\frac{240\alpha M^3}{r^9}
    +\frac{468\alpha^2M^4}{r^{12}}.
\end{aligned}
\end{equation}
The leading divergence is $K\sim468\alpha^2M^4/r^{12}$, compared
with the $r^{-6}$ divergence of the classical string. The leading power
comes from squaring the contribution of the $r^{-4}$ correction to the
Riemann tensor. In addition,
$f(r)\sim\alpha M^2/r^4>0$ near the origin, so the normal to a surface
of constant $r$ is spacelike there. The central singularity is therefore
timelike, as in the Reissner--Nordstr\"om causal structure.

At large radius, the metric function approaches its AdS form,
\begin{equation}
f(r)=\frac{r^2}{\ell^2}+\mathcal{O}(r^{-1}).
\label{fasymp}
\end{equation}
The decaying terms in the curvature scalars leave the constant-curvature
values
\begin{equation}
\lim_{r\to\infty}\mathcal{R}(r)=-\frac{12}{\ell^2},
\qquad
\lim_{r\to\infty}K(r)=\frac{24}{\ell^4}.
\label{Klimit1}
\end{equation}
These limits give the asymptotic curvature of four-dimensional AdS.

\subsection{Horizon radii and extremality}

\begin{figure*}[t]
\centering
\panel{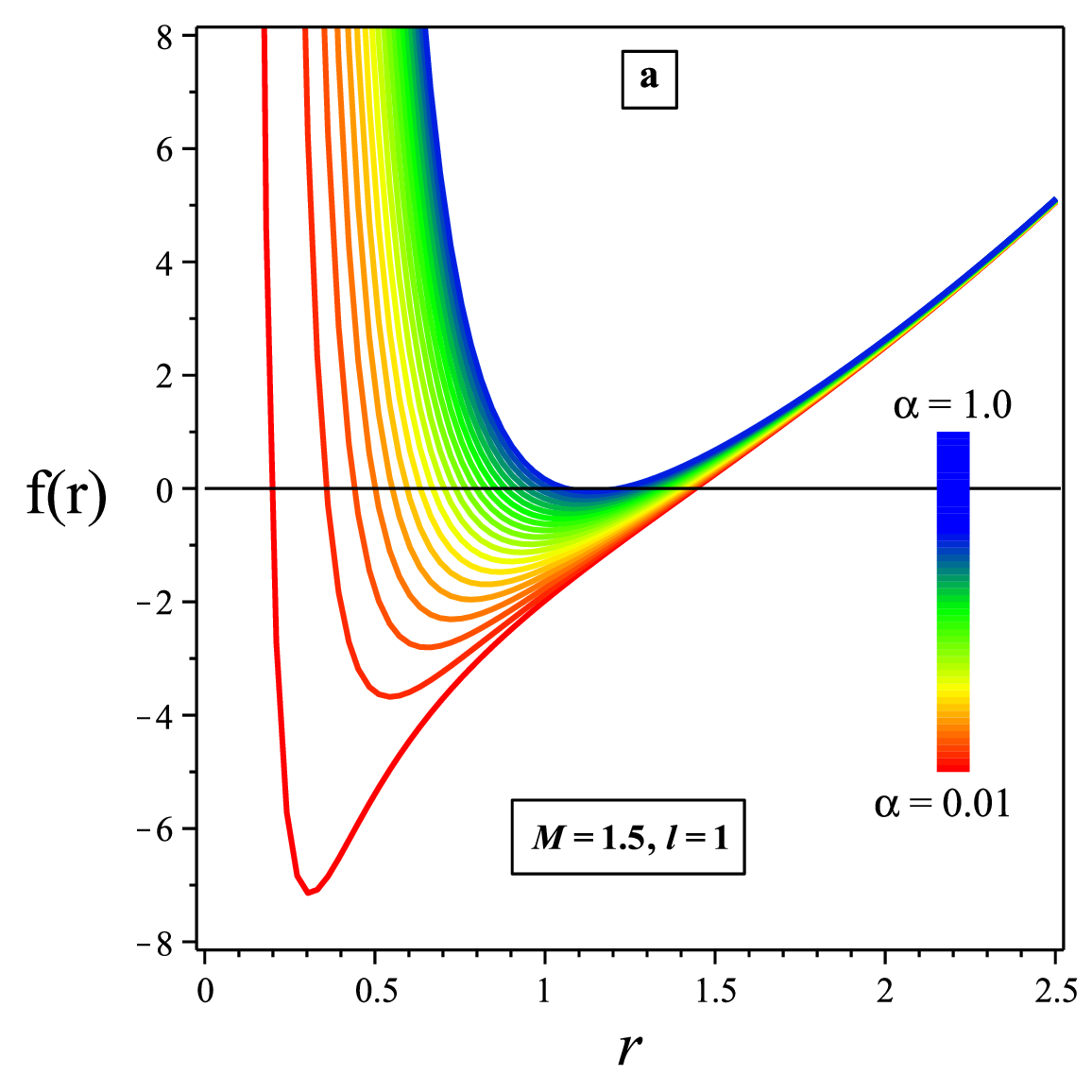}{0.30}{a}\hfill
\panel{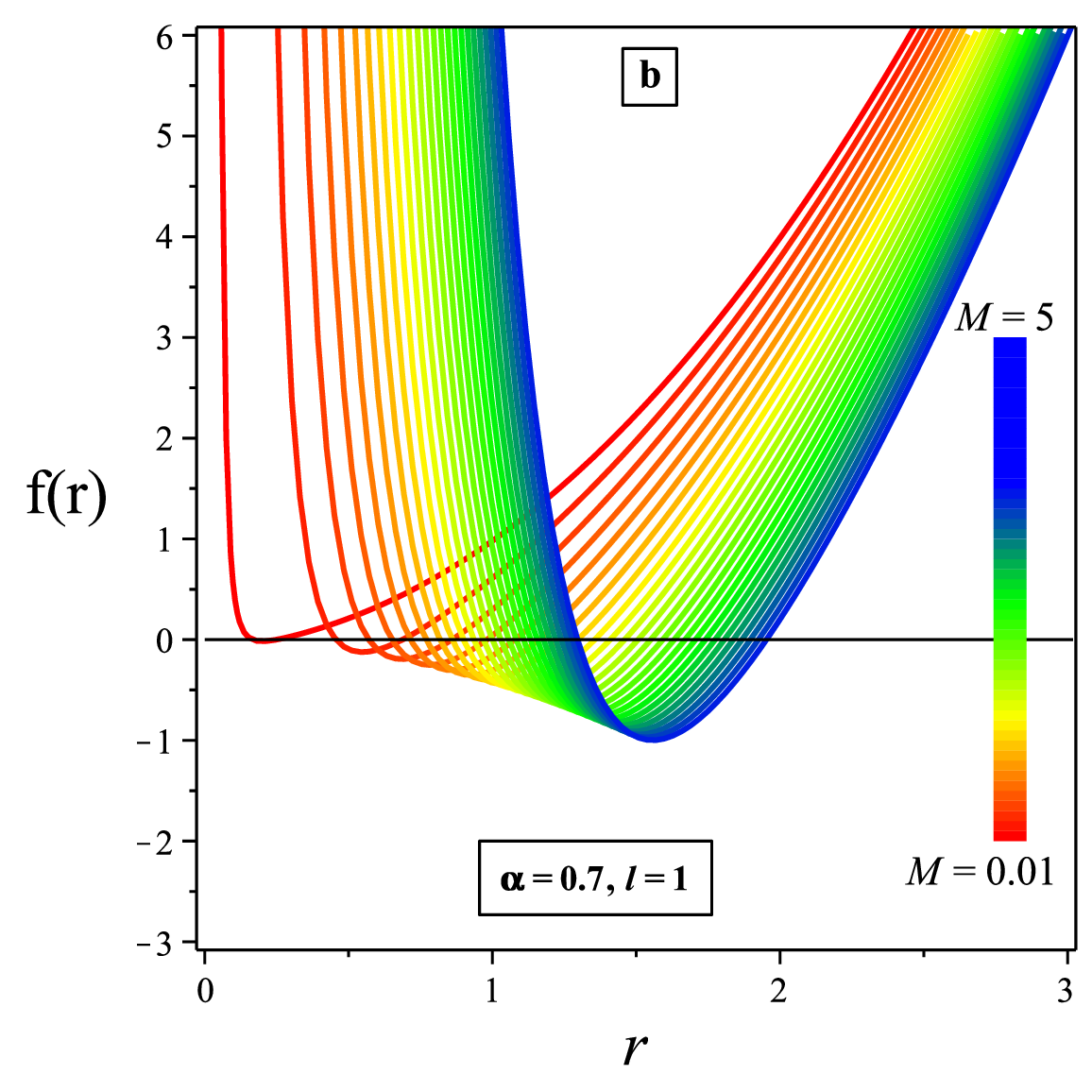}{0.30}{b}\hfill
\panel{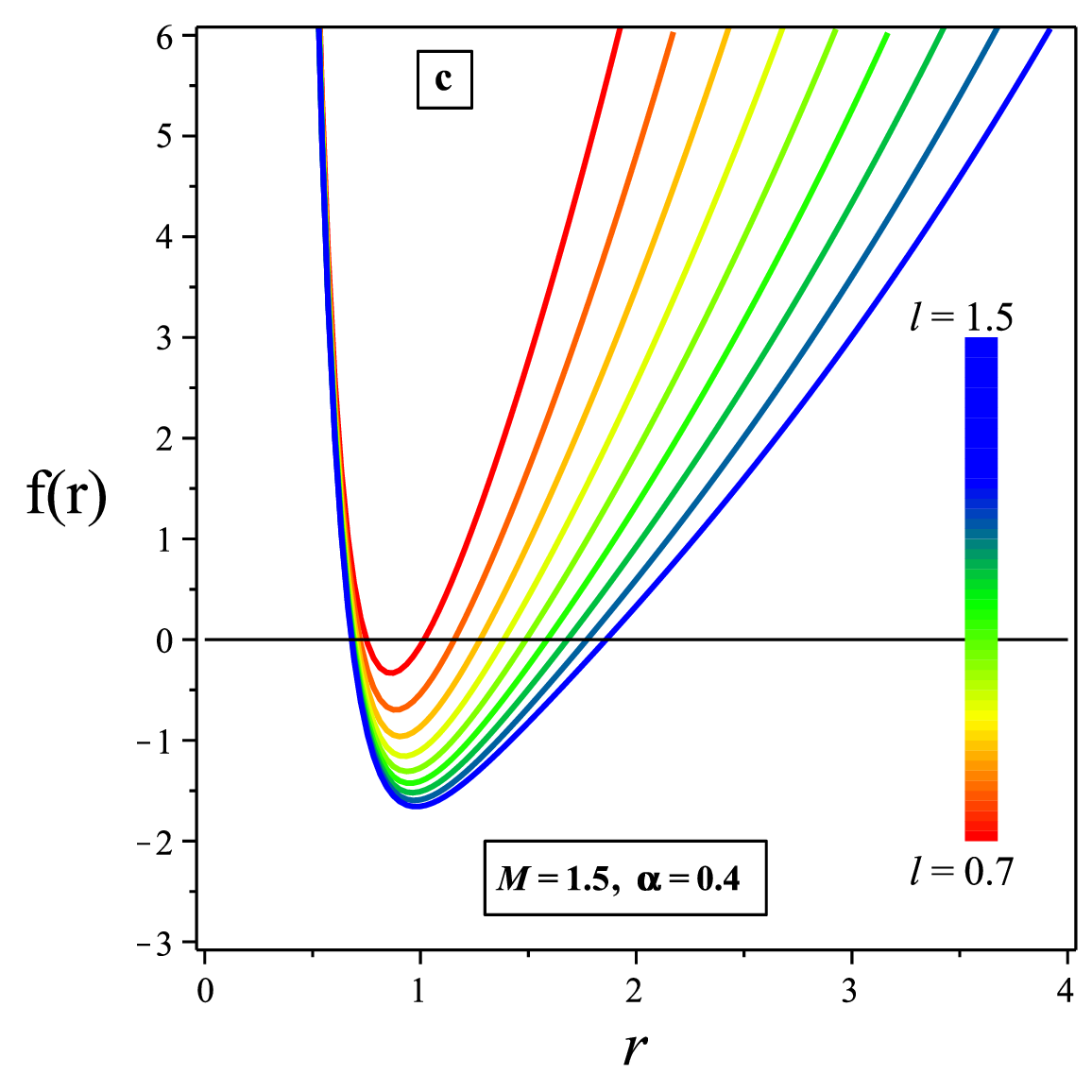}{0.30}{c}
\caption{Metric function $f(r)$ as a function of $r$ for variations in
(a) the quantum deformation $\alpha$, (b) the mass parameter $M$, and
(c) the AdS radius $\ell$.}
\label{fig1}
\end{figure*}

The horizon radii are the positive roots of $f(r)$, since the static
Killing field becomes null at those radii. The horizon equation reads
\begin{equation}
\frac{r^2}{\ell^2}-\frac{2M}{r}+\frac{\alpha M^2}{r^4}=0.
\end{equation}
For $r>0$, multiplying by $\ell^2r^4$ gives the polynomial
\begin{equation}
r^6-2M\ell^2r^3+\alpha M^2\ell^2=0.
\end{equation}
Its dependence on $r^3$ suggests introducing $u=r^3$. In this variable
the equation is quadratic,
\begin{equation}
u^2-2M\ell^2u+\alpha M^2\ell^2=0.
\end{equation}
The quadratic formula gives the two candidate values
\begin{equation}
u_\pm=M\ell^2\left(1\pm\sqrt{1-\frac{\alpha}{\ell^2}}\right).
\end{equation}
Taking the positive cube roots of the admissible values of $u_\pm$ gives
\begin{equation}
r_\pm=(M\ell^2)^{1/3}
  \left(1\pm\sqrt{1-\frac{\alpha}{\ell^2}}\right)^{1/3}.
\label{roots}
\end{equation}
For $M>0$ and $\alpha>0$, the discriminant fixes the range for horizon
formation,
\begin{equation}
\ell^2\geq\alpha\quad\Longleftrightarrow\quad
\frac{\alpha}{\ell^2}\leq1.
\label{admissibility}
\end{equation}
For $0<\alpha<\ell^2$, the larger root is the event horizon,
\begin{equation}
r_h=(M\ell^2)^{1/3}
  \left(1+\sqrt{1-\frac{\alpha}{\ell^2}}\right)^{1/3}.
\label{event-horizon}
\end{equation}
At fixed values of the other parameters, $r_h$ increases with $M$ or
$\ell$ and decreases with $\alpha$. The smaller root is the Cauchy
horizon,
\begin{equation}
r_{\rm C}=(M\ell^2)^{1/3}
  \left(1-\sqrt{1-\frac{\alpha}{\ell^2}}\right)^{1/3}.
\label{cauchy}
\end{equation}
It increases with $M$ or $\alpha$ and decreases with $\ell$.
At $\alpha=\ell^2$, the discriminant vanishes and the two horizons
coincide. The resulting double zero of $f$ has radius
\begin{equation}
r_e=(M\ell^2)^{1/3}.
\label{extremal}
\end{equation}
When $\alpha\to0$, the inner root approaches the singular point $r=0$,
and the outer root approaches the horizon of the classical AdS string,
\begin{equation}
\lim_{\alpha\to0}r_h=(2M\ell^2)^{1/3}.
\end{equation}
Figure~\ref{fig1} illustrates how the parameters affect $f(r)$.
For $\alpha>\ell^2$, the solution has no positive horizon root.
Within the admissible range, the outer horizon cloaks the singularity.
This is a statement about the causal structure of the static solution.

\section{Thermodynamics}
\label{Sec:Thermodynamics}

We begin with the outer-horizon temperature and entropy and use them to
construct the thermodynamic energy at fixed $\ell$ and $\alpha$. We then
examine the heat capacity and free energy before allowing the pressure
and quantum coupling to vary.

\subsection{Thermodynamic quantities}

The event horizon is the largest positive root of $f(r_h)=0$. Solving
this condition for the metric mass parameter gives two branches,
\begin{equation}
M=\frac{r_h^3}{\alpha}
  \left(1\pm\sqrt{1-\frac{\alpha}{\ell^2}}\right).
\label{eq:mass_branches}
\end{equation}
Their classical behavior follows from the expansion
\begin{equation}
\sqrt{1-\frac{\alpha}{\ell^2}}
 =1-\frac{\alpha}{2\ell^2}-\frac{\alpha^2}{8\ell^4}
   +\mathcal{O}(\alpha^3).
\end{equation}
The minus branch has the finite limit $M\to r_h^3/(2\ell^2)$, while the
plus branch grows as $2r_h^3/\alpha$. We use the minus branch, which
corresponds to the outer horizon in Eq.~\eqref{event-horizon}. For
$0<\alpha<\ell^2$, the other branch instead expresses the metric mass
parameter in terms of the Cauchy horizon radius.

The surface gravity is $\kappa=f'(r_h)/2$. Inserting the selected mass
branch into $T=\kappa/(2\pi)$ yields
\begin{equation}
T=\frac{3r_h}{2\pi\ell^2}
  -\frac{3r_h}{2\pi\alpha}
   \left(1-\sqrt{1-\frac{\alpha}{\ell^2}}\right).
\label{eq:Hawking_temperature}
\end{equation}
At fixed nonextremal couplings, $T$ is proportional to $r_h$, tends to
zero as $r_h\to0$, and grows without bound as $r_h\to\infty$.
The finite-radius extremal solution instead occurs at
$\alpha=\ell^2$, where $T=0$ even for $r_h>0$.
In the weak-deformation regime, $\alpha/\ell^2\ll1$, the temperature is
\begin{equation}
T=\frac{3r_h}{4\pi\ell^2}
  -\frac{3\alpha r_h}{16\pi\ell^4}
  +\mathcal{O}(\alpha^2).
\end{equation}
The first-order term lowers the temperature at fixed $r_h$ and $\ell$.
At fixed $r_h$ and $\alpha>0$, the dependence on $\ell$ is
nonmonotonic. Writing $s=\sqrt{1-\alpha/\ell^2}$ gives
$T=(3r_h/2\pi\alpha)s(1-s)$, with a maximum at $s=1/2$.

To compute the entropy, we apply the Bekenstein--Hawking area law,
\begin{equation}
S=\frac{A_H}{4}.
\label{eq:Entropy_def}
\end{equation}
We use the compactification $0\leq z<\ell$ and take the azimuthal angle
$\phi$ to have period $2\pi$. The induced metric on the horizon gives
\begin{equation}
\begin{aligned}
A_H={}&\int_0^{2\pi}d\phi\int_0^\ell dz\,
       \left.\sqrt{g_{\phi\phi}g_{zz}}\,\right|_{r=r_h}\\
    ={}&2\pi r_h^2.
\end{aligned}
\label{eq:Area}
\end{equation}
With this longitudinal normalization, the entropy is
\begin{equation}
S=\frac{\pi r_h^2}{2}.
\label{eq:Entropy_final}
\end{equation}
We define the thermodynamic energy $\mathcal{M}$ by integrating the
fixed-coupling first law $d\mathcal{M}=T\,dS$ and choosing zero energy
at $r_h=0$. This prescription gives
\begin{equation}
\begin{aligned}
\mathcal{M}
 &=\int_0^{r_h}T(r_h')\,\pi r_h'\,dr_h'\\
 &=\frac{r_h^3}{2\ell^2}
 -\frac{r_h^3}{2\alpha}
  \left(1-\sqrt{1-\frac{\alpha}{\ell^2}}\right).
\end{aligned}
\label{eq:Mass_final}
\end{equation}
The integrated quantity $\mathcal{M}$ is defined by this first-law
prescription. Writing $s=\sqrt{1-\alpha/\ell^2}$, the outer-horizon
condition gives $M=r_h^3/[\ell^2(1+s)]$, while
$\mathcal{M}=sM/2$. At a nonzero extremal radius, $M$ is finite even
though the adopted normalization gives $\mathcal{M}=0$. Identifying
$\mathcal{M}$ with a conserved gravitational energy would require an
independent charge calculation. The reality of the square root
imposes the same parameter constraint as the horizon analysis,
\begin{equation}
1-\frac{\alpha}{\ell^2}\geq0\quad\Longrightarrow\quad\alpha\leq\ell^2.
\end{equation}
At fixed nonextremal couplings, $\mathcal{M}$ is positive and scales as
$r_h^3$. At $\alpha=\ell^2$, the two terms in Eq.~\eqref{eq:Mass_final}
cancel for the adopted energy normalization. In the weak-deformation
regime, the expansion gives
\begin{equation}
\begin{aligned}
\mathcal{M}={}&\frac{r_h^3}{4\ell^2}
 -\frac{\alpha r_h^3}{16\ell^4}
 -\frac{\alpha^2r_h^3}{32\ell^6}
 +\mathcal{O}(\alpha^3).
\end{aligned}
\label{eq:Mass_expanded}
\end{equation}
The terms shown lower the integrated energy relative to its classical
value at fixed $r_h$ and $\ell$. At fixed $r_h$ and $\alpha>0$,
$\mathcal{M}$ has the same nonmonotonic dependence on $\ell$ as $T$,
since both are proportional to $s(1-s)$.

\subsection{Thermodynamic stability}

We use the heat capacity to test local stability against thermal
fluctuations at fixed $\ell$ and $\alpha$. Along the nonextremal family,
$r_h$ parametrizes both the temperature and the entropy, so
\begin{equation}
C=T\left(\frac{\partial S}{\partial T}\right)_{\ell,\alpha}
 =T\left(\frac{\partial S/\partial r_h}
               {\partial T/\partial r_h}\right).
\label{eq:C1}
\end{equation}
For fixed couplings, $dS/dr_h=\pi r_h$ and $dT/dr_h=T/r_h$.
The ratio therefore gives
\begin{equation}
C=\pi r_h^2.
\label{eq:C_final}
\end{equation}
This quantity is positive and finite at every $r_h>0$ on the
nonextremal branch. Its regularity excludes a Davies-type divergence~\cite{Davies1977RSPSA} in
this response function. At exact extremality, $T$ and $dT/dr_h$
both vanish at fixed couplings. Equation~\eqref{eq:C_final} then gives
the limiting value from the nonextremal branch.

\begin{figure*}[t]
\centering
\panel{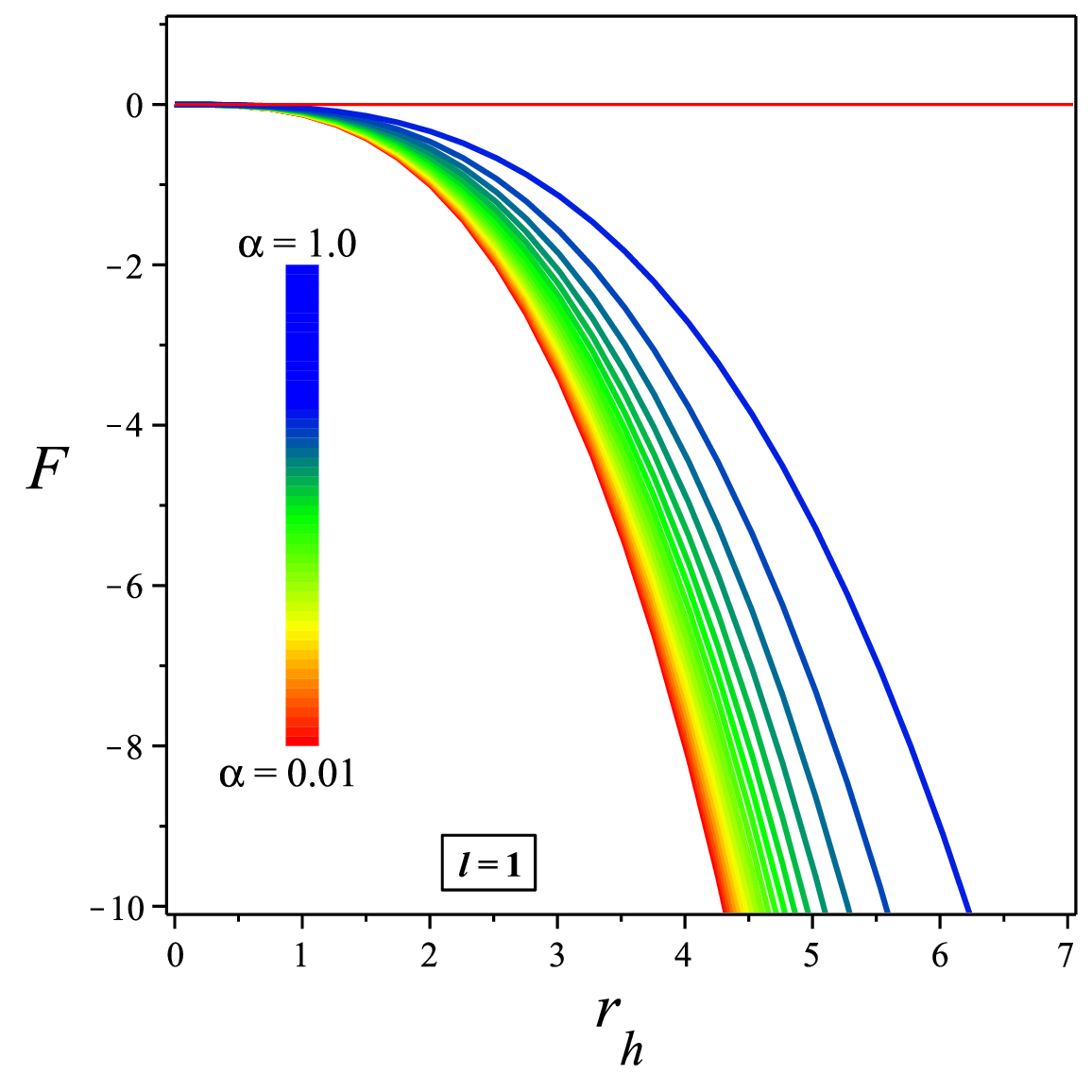}{0.44}{a}\hfill
\panel{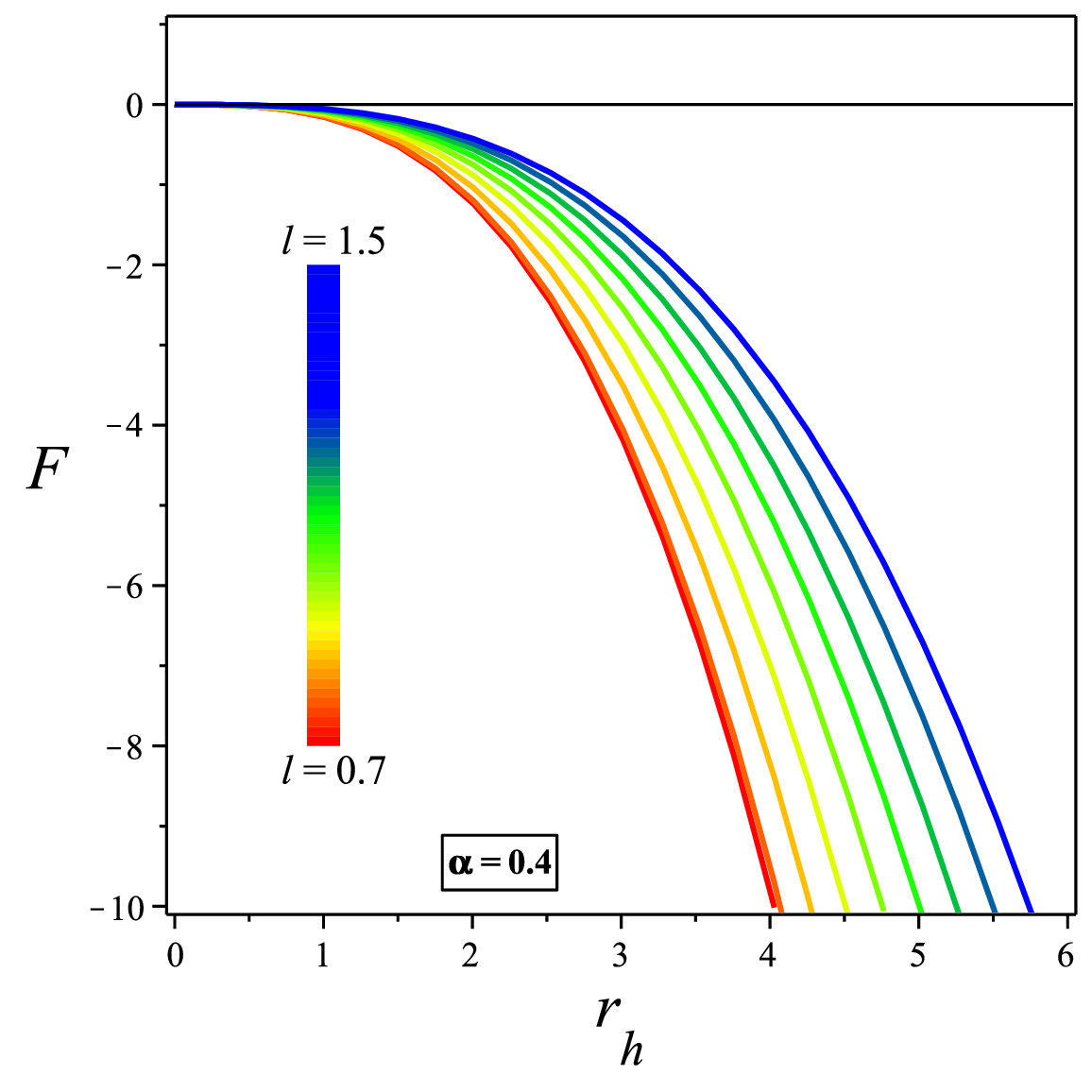}{0.44}{b}
\caption{Helmholtz free energy $F$ as a function of the event horizon
radius $r_h$ for variations in (a) the quantum deformation $\alpha$ and
(b) the AdS radius $\ell$.}
\label{fig2}
\end{figure*}

In the canonical ensemble at fixed couplings, the Helmholtz free
energy measures the competition between the integrated energy and the
entropy term. Its defining relation is
\begin{equation}
F=\mathcal{M}-TS.
\label{eq:F_def}
\end{equation}
Using Eqs.~\eqref{eq:Mass_final}, \eqref{eq:Hawking_temperature},
and~\eqref{eq:Entropy_final}, we obtain
\begin{equation}
F(r_h)=\frac{r_h^3}{4\alpha}
 \left(1-\frac{\alpha}{\ell^2}
          -\sqrt{1-\frac{\alpha}{\ell^2}}\right).
\label{eq:F_profile}
\end{equation}
Writing the bracket as $s^2-s$ makes its sign explicit.
For $0<\alpha<\ell^2$ and $r_h>0$, $F<0$ relative to the adopted
zero. At exact extremality $F=0$, and the classical limit is
$F\to-r_h^3/(8\ell^2)$. A comparison with a distinct thermal background
requires evaluating its free energy with matched boundary conditions
and the same normalization. Figure~\ref{fig2} illustrates the
dependence of $F$ on the horizon radius and the couplings.

\subsection{Extended phase space and Smarr relation}

Allowing the AdS curvature and the quantum deformation to vary introduces
two work terms into the first law. We express the cosmological constant
as the pressure
\begin{equation}
P=-\frac{\Lambda}{8\pi}=\frac{3}{8\pi\ell^2}.
\label{eq:Pressure_def}
\end{equation}
In this description, $\mathcal{M}$ is the enthalpy function. Substituting
$r_h=\sqrt{2S/\pi}$ and $\ell^{-2}=8\pi P/3$ into
Eq.~\eqref{eq:Mass_final} gives
\begin{equation}
\begin{aligned}
\mathcal{M}(S,P,\alpha)
 ={}&\frac{8SP}{3}\left(\frac{2S}{\pi}\right)^{1/2}\\
 &-\frac{1}{2\alpha}\left(\frac{2S}{\pi}\right)^{3/2}
 \left[1-\sqrt{1-\frac{8\pi\alpha P}{3}}\right].
\end{aligned}
\label{eq:MSPa}
\end{equation}
Its differential defines the conjugates to entropy, pressure, and the
quantum coupling,
\begin{equation}
d\mathcal{M}=T\,dS+V\,dP+\mathcal{A}\,d\alpha.
\label{eq:Extended_First_Law}
\end{equation}
The entropy derivative at fixed $P$ and $\alpha$ reproduces the
surface-gravity temperature,
\begin{equation}
\begin{aligned}
T
 &=\left(\frac{\partial\mathcal{M}}{\partial S}\right)_{P,\alpha}\\
 &=4P\left(\frac{2S}{\pi}\right)^{1/2}
   -\frac{3}{2\pi\alpha}\left(\frac{2S}{\pi}\right)^{1/2}
    \left[1-\sqrt{1-\frac{8\pi\alpha P}{3}}\right].
\end{aligned}
\label{eq:T_conj}
\end{equation}
The pressure derivative at fixed entropy and quantum coupling gives the
thermodynamic volume,
\begin{equation}
\begin{aligned}
V
 &=\left(\frac{\partial\mathcal{M}}{\partial P}\right)_{S,\alpha}\\
 &=\frac{8S}{3}\left(\frac{2S}{\pi}\right)^{1/2}
   \left[1-\frac{1}{2\sqrt{1-8\pi\alpha P/3}}\right].
\end{aligned}
\label{eq:V_conj}
\end{equation}
The remaining derivative gives the work conjugate to variations in
$\alpha$,
\begin{equation}
\begin{aligned}
\mathcal{A}
 &=\left(\frac{\partial\mathcal{M}}{\partial\alpha}\right)_{S,P}\\
 &=\frac{1}{2\alpha^2}\left(\frac{2S}{\pi}\right)^{3/2}
    \left[1-\sqrt{1-\frac{8\pi\alpha P}{3}}\right]\\
 &\quad-\frac{4SP}{3\alpha\sqrt{1-8\pi\alpha P/3}}
         \left(\frac{2S}{\pi}\right)^{1/2}.
\end{aligned}
\label{eq:A_conj}
\end{equation}
Both derivatives are finite for $0<8\pi\alpha P/3<1$ and diverge
on approach to extremality at fixed nonzero $S$ and $P$ or $\alpha$.
The sign of $V$ follows from $1-1/(2s)$. It is positive for $s>1/2$,
zero at $s=1/2$, and negative for $s<1/2$. This derivative is a
response of the integrated enthalpy to pressure and need not coincide
with a geometric volume.

To obtain the Smarr relation, we use the length dimensions
$[\mathcal{M}]=L$, $[S]=L^2$, $[P]=L^{-2}$, and $[\alpha]=L^2$.
Under a length rescaling by $\lambda$, they imply
\begin{equation}
\begin{gathered}
\mathcal{M}\to\lambda\mathcal{M},\qquad S\to\lambda^2S,\\
P\to\lambda^{-2}P,\qquad \alpha\to\lambda^2\alpha.
\end{gathered}
\end{equation}
In the enthalpy function, this rescaling leaves $\alpha P$ invariant and
gives the homogeneity relation
\begin{equation}
\mathcal{M}(\lambda^2 S,\lambda^{-2}P,\lambda^2\alpha)
 =\lambda\mathcal{M}(S,P,\alpha).
\label{eq:Homogeneity}
\end{equation}
Differentiating with respect to $\lambda$ at $\lambda=1$ gives the
weighted Euler identity,
\begin{equation}
\begin{aligned}
\mathcal{M}={}&2S\left(\frac{\partial\mathcal{M}}{\partial S}\right)_{P,\alpha}
 -2P\left(\frac{\partial\mathcal{M}}{\partial P}\right)_{S,\alpha}\\
 &+2\alpha\left(\frac{\partial\mathcal{M}}{\partial\alpha}\right)_{S,P}.
\end{aligned}
\label{eq:Euler_Identity}
\end{equation}
Identifying the derivatives with their respective conjugates gives the
Smarr formula,
\begin{equation}
\mathcal{M}=2(TS-PV)+2\alpha\mathcal{A}.
\label{eq:ModifiedSmarr}
\end{equation}
The extra term follows from the length dimension of $\alpha$.
The combination $-2PV+2\alpha\mathcal{A}$ has a finite limit as
extremality is approached, even though the two work conjugates diverge
separately.

\section{Scalar quasinormal modes of the near-extremal throat}
\label{Sec:QNM}

Close to extremality, the splitting of the two horizons decreases and introduces a
small radial scale. Expanding the metric on that scale isolates a
two-dimensional AdS black hole. We use this limiting geometry to solve
the scalar wave equation and impose the boundary conditions that define
the throat spectrum.

\subsection{Near-extremal throat geometry}
\label{Sec:ThroatGeometry}

To obtain the metric describing the near-extremal throat geometry, we first identify the point at which a degenerate horizon emerges. This requires determining the conditions under which the lapse function has a double zero, that is
\begin{equation}
    f(r)=f'(r)=0
    \label{double}
\end{equation}
To display its
dependence on the parameters, we write the lapse as
\begin{equation}
f(r)=\frac{r^2}{\ell^2}-\frac{2M}{r}+\frac{\alpha M^2}{r^4}.
\label{eq:f_qos}
\end{equation}
Imposing the condition of Eq.~(\ref{double}) to the lapse function and defining the degenerate radius as $r=r_0$, gives
\begin{equation}
r_0^3=\alpha M,\qquad \alpha=\ell^2.
\end{equation}
Thus $r_0$ equals the radius in Eq.~\eqref{extremal}. Holding $M$ and
$\ell$ fixed, we set $\alpha=\ell^2(1-\delta^2)$ with
$0<\delta\ll1$ and write $r=r_0+x$. To leading order for
$x/r_0=\mathcal{O}(\delta)$, the lapse becomes
\begin{equation}
f(x)\simeq\frac{9x^2}{\ell^2}-\frac{\delta^2r_0^2}{\ell^2}.
\end{equation}
Introducing the AdS$_2$ radius $R_A=\ell/3$ and the outer throat
horizon position $x_+=\delta r_0/3$ puts the leading-order lapse in
the form
\begin{equation}
f(x)=\frac{x^2-x_+^2}{R_A^2}.
\label{eq:f_throat}
\end{equation}
In the transverse part of Eq.~\eqref{eq:metric}, we replace $r$ by $r_0$
at the same order. This yields the throat metric
\begin{equation}
\begin{aligned}
ds^2={}&-\frac{x^2-x_+^2}{R_A^2}\,dt^2
         +\frac{R_A^2}{x^2-x_+^2}\,dx^2\\
       &+r_0^2\,d\phi^2+\frac{r_0^2}{\ell^2}\,dz^2.
\end{aligned}
\label{eq:throat_metric}
\end{equation}
The $(t,x)$ sector is an AdS$_2$ black hole. The angular and compactified
longitudinal directions have constant metric coefficients at this order,
so their momenta enter the radial wave equation as mass contributions.

\subsection{Scalar wave equation and boundary conditions}

We consider a minimally coupled neutral scalar of mass $m$ on the
throat metric \eqref{eq:throat_metric}. Its equation is
\begin{equation}
(\nabla_\mu\nabla^\mu-m^2)\Phi=0.
\end{equation}
We separate the field as
\begin{equation}
\Phi(t,x,\phi,z)=e^{-i\omega t+iL\phi+ikz}R(x).
\end{equation}
Periodicity in $\phi$ gives $L\in\mathbb{Z}$. For the longitudinal
identification $z\sim z+\ell$, $k=2\pi j/\ell$ with $j\in\mathbb{Z}$.
Substituting the separated field and multiplying by $R_A^2$ gives
\begin{equation}
\begin{aligned}
 &\partial_x\!\left[(x^2-x_+^2)\partial_x R\right]\\
 &\quad+\left(
 \frac{\omega^2R_A^4}{x^2-x_+^2}
 -m_{\mathrm{eff}}^2R_A^2\right)R=0,
\end{aligned}
\label{eq:radial_KG}
\end{equation}
where the transverse momenta contribute through the inverse metric,
\begin{equation}
m_{\mathrm{eff}}^2=m^2+\frac{L^2}{r_0^2}
+\frac{k^2\ell^2}{r_0^2}.
\end{equation}

Lets change our coordinates to $y=(x-x_+)/(x+x_+)$, with the outer horizon at $y=0$ and the
AdS$_2$ boundary at $y=1$. In relation to this coordinates, the radial tortoise coordinate is
$x_*=R_A^2\ln y/(2x_+)$. Close to the throat horizon, $y \rightarrow 0$, we want a solution for the scalar field that behaves as an ingoing wave, that is $e^{-i\omega(t+x_*)}$. This way we can identify the horizon factor as
$y^{-i\tilde a/2}$, where $\tilde a=\omega R_A^2/x_+$. To obtain the asymptotic behavior close to the AdS$_2$ boundary, $y \rightarrow 1$, we assume that $R(y) \approx (1-y)^n$, which leads to the boundary exponents $n_{+}=\Delta$ and $n_{-}=1-\Delta$, with
\begin{equation}
\nu=\sqrt{\frac14+m_{\mathrm{eff}}^2 R_A^2},
\qquad \Delta=\frac12+\nu.
\end{equation}
Therefore, we can assume the radial solution of $\Phi$ to be of the form $R=y^{-i\tilde a/2}(1-y)^\Delta H(y)$, which reduces
Eq.~\eqref{eq:radial_KG} to the Gauss hypergeometric equation with
parameters $a=\Delta-i\tilde a$, $b=\Delta$, and $c=1-i\tilde a$.
The horizon-normalized ingoing solution is
\begin{equation}
\begin{aligned}
R_{\mathrm{in}}(y)
={}&y^{-i\tilde a/2}(1-y)^\Delta\\
&\times {}_2F_1\bigl(\Delta-i\tilde a,\Delta;
                    1-i\tilde a;y\bigr).
\end{aligned}
\label{eq:ingoing_radial}
\end{equation}
The ingoing solution at exceptional frequencies is defined by
continuation in $\omega$ at fixed effective mass.

\subsection{Throat spectrum}

For $\nu>0$, the Dirichlet prescription sets the coefficient of the
slower falloff, $(1-y)^{1-\Delta}$, to zero. The connection formula
for Eq.~\eqref{eq:ingoing_radial} gives this coefficient as
\begin{equation}
B(\omega)=
\frac{\Gamma(1-i\tilde a)\Gamma(2\Delta-1)}
     {\Gamma(\Delta-i\tilde a)\Gamma(\Delta)}.
\label{eq:slow_falloff}
\end{equation}
For noninteger $\Delta$, $B(\omega)$ vanishes at
$\Delta-i\tilde a=-n$ with $n=0,1,2,\ldots$. The resulting frequencies
are
\begin{equation}
\omega_n=-i\frac{x_+}{R_A^2}(n+\Delta)
        =-i\frac{3r_0\delta}{\ell^2}(n+\Delta).
\label{eq:QNM_freq}
\end{equation}
They are purely damped, with a spacing in the damping rates proportional
to $\delta$ at fixed $M$ and $\ell$.

\begin{figure}[t]
    \centering
    \includegraphics[width=\columnwidth]{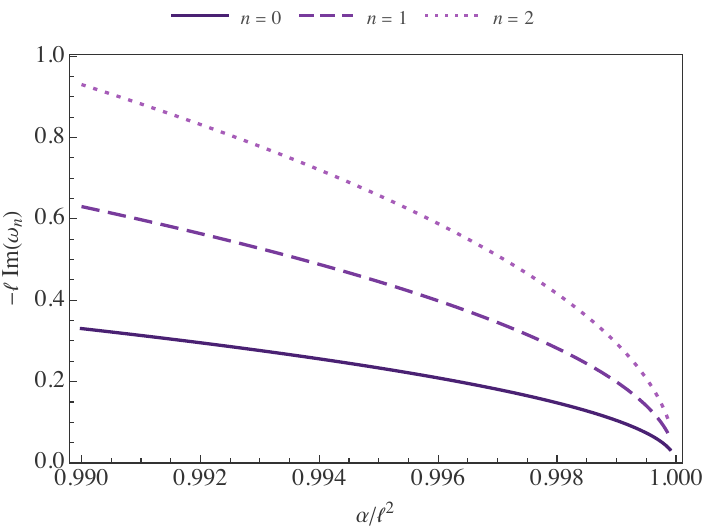}
    \caption{Dimensionless damping rates $-\ell\,\mathrm{Im}\,\omega_n$
    of the neutral scalar modes in the near-extremal $\mathrm{AdS}_2$
    throat as functions of $\alpha/\ell^2$. The curves show the
    fundamental mode ($n=0$) and the first two overtones ($n=1,2$).}
    \label{fig:throat_qnm_damping}
\end{figure}

Figure~\ref{fig:throat_qnm_damping} shows that the damping rates decrease
as $\alpha/\ell^2$ approaches unity. Equation~\eqref{eq:QNM_freq} gives
this dependence through the factor
$\delta=\sqrt{1-\alpha/\ell^2}$. At fixed coupling, higher overtones
decay faster than the fundamental mode. Their damping rates draw closer
together as the spacing, $3(r_0/\ell)\delta$ in dimensionless units,
decreases. The curves describe the approach to extremality from
$\alpha<\ell^2$.

For a positive integer $\Delta=N$, the candidate poles cancel in
Eq.~\eqref{eq:slow_falloff}. The gamma-function ratio becomes
$\Gamma(1-i\tilde a)/\Gamma(N-i\tilde a)
=1/\prod_{j=1}^{N-1}(j-i\tilde a)$ and has no zeros.
In particular, $m_{\mathrm{eff}}=0$ gives $B(\omega)=1$. At the
Breitenlohner--Freedman bound $\nu=0$, the two powers coalesce and
the analogous prescription removes the $(1-y)^{1/2}\ln(1-y)$ term.
Its coefficient is proportional to
$\Gamma(1-i\tilde a)/\Gamma(1/2-i\tilde a)$, giving
Eq.~\eqref{eq:QNM_freq} with $\Delta=1/2$ for this boundary prescription.

These frequencies belong to the isolated throat. Determining the
full black-string spectrum requires matching the throat solution to
the exterior.

\section{Conclusions}
\label{Sec:Conclusion}

We obtained an exact static solution of Einstein's equations by adapting
the radial dependence of the effective qOS source to cylindrical symmetry.
The source produces a positive $r^{-4}$ contribution to the lapse while
preserving the leading AdS behavior at infinity. At small radius, the
same contribution changes the character of the core. The Kretschmann
scalar grows as $r^{-12}$ for positive deformation, and the lapse is
positive near the axis, making the central curvature singularity
timelike. For $0<\alpha<\ell^2$, an outer event horizon and an inner
Cauchy horizon enclose the singularity. The horizons merge when
$\alpha=\ell^2$. As $\alpha$ tends to zero, the inner radius shrinks to
the origin and the outer radius approaches its classical value.

The fixed-coupling thermodynamics is controlled by the different
dependence of the temperature and entropy on the horizon size. The
temperature is linear in $r_h$ on the nonextremal branch, while the
entropy grows as $r_h^2$. Their derivatives give
$C=\pi r_h^2>0$, which establishes local thermal stability along that
branch. The free energy obtained from the integrated first law
is negative relative to the adopted zero and vanishes at finite-radius
extremality. To determine whether this AdS solution is thermodynamically preferred over another one, their free energies must be compared under the same boundary conditions.
Varying the
cosmological pressure and the quantum deformation gives an extended first
law and a Smarr relation with a coupling work term. Although the two work
conjugates become singular at the extremal boundary, their weighted
combination in the Smarr relation stays finite.

The near-extremal expansion gives an AdS$_2$ black hole in the radial and
temporal directions. The momenta along the two remaining directions
shift the effective scalar mass and therefore the falloff at the throat
boundary. For generic scalar parameters, the ingoing and Dirichlet
conditions select a purely imaginary sequence whose spacing is
proportional to the horizon separation. These modes describe
relaxation in the isolated throat. Matching the throat solution to
the asymptotic AdS region is required to determine which modes occur
in the full black-string spacetime.

\newcommand{\ackText}{%
L.G.B. would like to thank the Coordenação de Aperfeiçoamento de Pessoal de Nível Superior -- Brasil (CAPES) -- Finance Code 001 for financial support. L.G.B. also wishes to express gratitude to CENTRA for its hospitality. B. Eslam Panah thanks the University of Mazandaran. The authors acknowledge the use of AI tools for language polishing and improving
the clarity of the manuscript. %
}
\ifapslayout
  \begin{acknowledgments}
    \ackText
  \end{acknowledgments}
\else
  \section*{Acknowledgments}
  \ackText
\fi

\IfFileExists{reference.bib}{%
  \ifapslayout
    \bibliographystyle{apsrev4-2}%
  \else
    \bibliographystyle{unsrtnat}%
  \fi
  \bibliography{reference}%
}{}

\end{document}